\documentclass[pdflatex,iicol,sn-mathphys-num]{sn-jnl}
\usepackage{amsmath,amssymb,bm,mathtools,graphicx,booktabs,array}
\newcommand{\dd}{\mathrm{d}}\newcommand{\eps}{\varepsilon}\newcommand{\R}{\mathbb R}\newcommand{\ee}{\mathrm e}
\begin{document}
\title[Screened interactions in deformed nanotubes]{Screened Coulomb interactions in deformed semiconductor nanotubes: a boundary integral approach}
\author[1]{\fnm{D.} \sur{Felbacq}}
\author[1]{\fnm{E.} \sur{Rousseau}}
\affil[1]{\orgdiv{Laboratoire Charles Coulomb (L2C), UMR 5221}, \orgname{CNRS and Universit\'e de Montpellier}, \orgaddress{\postcode{34095}, \city{Montpellier}, \country{France}}}
\abstract{Deforming a thin semiconductor changes the spatial separation of charge carriers and their dielectric screening, even at fixed intrinsic metric. We quantify the electrostatic contribution to the excitonic response, independently of strain-induced band-edge shifts, for finite-thickness nanotubes undergoing ovalization or flattening at fixed perimeter. To distinguish these effects, we calculate the screened electron--hole attraction and the polarization self-energies consistently using a boundary integral Green function, validated against circular Fourier--Bessel solutions and independent finite-element calculations. In ovalized tubes the neutral-pair energy depends on the orientation of the pair, with comparable geometric and polarization contributions in a representative case. The projected electrostatic centre-of-mass potential has a range below 2.4 meV for the two ovalizations studied, an order of magnitude smaller than an illustrative geometric confinement contribution. In a flattened tube of nominal radius 5 nm, a planar bilayer approximation misses about 19 meV of single-carrier polarization energy, yet the correction for a neutral axial pair separated by 1.2 nm is only 0.16 meV. For folded MoS$_2$ on a substrate, a calibrated locally planar model bounds the upper-wall transition blueshift by 12.5--29.3 meV for two substrate permittivities, well below the reported 90-meV photoluminescence blueshift. Within the stated model, static dielectric screening alone cannot account for that observation.}
\maketitle

\section{Introduction}
Folding or flattening a thin semiconductor changes the electrostatic environment of its charge carriers. Opposite sections of the same layer can approach one another and screen the Coulomb interaction, even when the intrinsic distances along the layer are preserved. This raises a physical question: how much of the change in exciton energies can be attributed to geometry and static dielectric screening alone? A particularly instructive experimental observation is the approximately 90-meV blueshift of the A-exciton photoluminescence peak reported for folded MoS$_2$ on SiO$_2$/Si \cite{crowne}. Flattened semiconductor nanotubes with racetrack-like sections also provide an experimentally relevant geometry, although their observed optical resonances need not be bare excitonic transitions \cite{split}.

The exciton binding energy is not by itself a measure of the shift of an optical transition. A change in dielectric screening affects both the attractive electron--hole interaction and the polarization energy associated with adding each carrier to the semiconductor. At fixed bare band gap, these contributions can oppose one another. A substantial modification of the screened attraction, or of the energy of an individual carrier, can therefore produce only a small shift of a neutral excitation. A realistic electrostatic assessment of deformation must evaluate both contributions within the same dielectric model.

In a planar semiconductor the Rytova--Keldysh (RK) potential describes screening by an ideal polarizable sheet \cite{keldysh}. For layers of finite thickness, Felbacq and Rousseau \cite{fr} separated the homogeneous Coulomb singularity from the dielectric polarization response and obtained an effective interaction by averaging over the transverse carrier distribution. The effects of finite transverse extent on excitons have also been studied by Garc\'ia Fl\'orez et al.\ \cite{florez}. Exact screened interactions and effective-mass exciton calculations for circular semiconductor tubes were developed by Kammerlander, Troiani and Goldoni \cite{ktg}. For noncircular sections the angular separation of variables is lost, and the screening depends on both carrier positions rather than on their relative coordinates alone. In the flattened limit, screening by the opposite wall competes with the finite perimeter of the connected structure.

We investigate two deformations at fixed midsurface perimeter: ovalization, which introduces a variation of curvature, and flattening, which brings two extended portions of the layer into close proximity. The intrinsic metric is unchanged, allowing us to isolate the electrostatic consequences of changing the embedding of the layer in three-dimensional space. The model does not assume that real deformed crystals are free of strain, nor does it include strain-induced band-edge shifts or changes in the atomic electronic structure. We assess the resulting orientation-dependent electron--hole energies, the electrostatic contribution to exciton centre-of-mass confinement, and the accuracy of a local planar bilayer approximation for a flattened tube. Finally, a supported-fold model calibrated to independent MoS$_2$ spectroscopic parameters is confronted with the reported photoluminescence shift, rather than fitted to it.

To carry out these comparisons we use a finite-thickness dielectric model with a boundary integral representation of the polarization Green function. The method builds on established induced-charge formulations \cite{boda}. Our contribution combines the planar singularity separation of Ref.~\cite{fr} with a two-interface treatment of generalized cylinders beyond the circular geometry of Ref.~\cite{ktg}. One factorization per axial wavenumber provides both attraction and self-energies, allowing us to quantify their cancellation in the flattened regime and to derive sign and upper-bound constraints for supported folds. Circular analytical solutions and independent finite-element calculations provide numerical benchmarks. The objective is to quantify the part of the excitonic response attributable to static electrostatics, and thereby to identify where additional physical mechanisms must be considered.

\section{Electrostatic formulation and boundary representation}
\begin{figure*}[t]\centering\includegraphics[width=\linewidth]{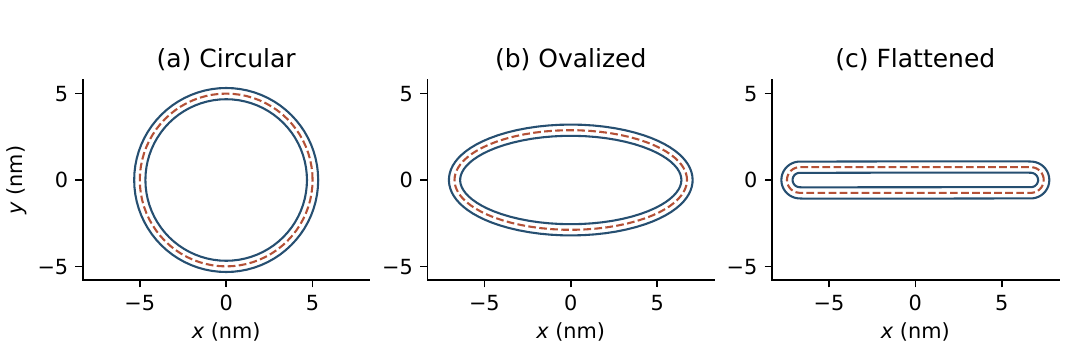}\caption{Three equal-perimeter sections ($R=5$ nm, $d=0.65$ nm): circle, ellipse ($\eta=0.4$), and a flattened, curvature-smoothed racetrack (central midsurface separation $h=1.5$ nm). Dashed lines: midsurface; solid lines: dielectric interfaces. All panels use the same spatial scale.}\label{fig:geometry}\end{figure*}

Let $\gamma(s)$ be a smooth simple closed planar curve of perimeter $P=2\pi R$, parametrized by arclength $s\in\R/(P\mathbb Z)$. With outward unit normal $n(s)$ and curvature convention $\partial_s n=\kappa\partial_s\gamma$, the layer is parametrized by
\begin{equation}
 X(s,z,u)=(\gamma(s)+u n(s),z),\quad |u|<d/2.
\end{equation}
We require the normal-offset map to be injective for $|u|\le d/2$, with $1+u\kappa(s)>0$. Here $d$ is the film thickness and $z$ is the axial coordinate. The metric is $(1+u\kappa)^2\dd s^2+\dd z^2+\dd u^2$. The section area $\int_0^P\int_{-d/2}^{d/2}(1+u\kappa)\dd u\dd s=Pd$ is shape independent. The midsurface metric is $\dd s^2+\dd z^2$ for all shapes in Fig.~\ref{fig:geometry}. This is a geometric isometry of the midsurface, not a claim that the atomic crystal is strain-free. The scalar absolute permittivities of the interior, film and exterior are $\eps_-,\eps_f,\eps_+>0$. The transverse interfaces are $\Gamma_1=\{\gamma(s)-dn(s)/2\}$ and $\Gamma_2=\{\gamma(s)+dn(s)/2\}$, in that order. They bound the enclosed interior and the union of the interior and film, respectively. Let $n_i$ be the outward unit normal of the region enclosed by $\Gamma_i$; both normals therefore point in the direction of increasing normal coordinate $u$ (the normal to the film at its inner boundary is $-n_1$).

For a unit source at $(y,0)$, with $y$ in the transverse film region, let $G(x,z;y,0)$ denote the Green function at transverse point $x\in\R^2$ and axial coordinate $z\in\R$. It satisfies $-\nabla\cdot(\eps\nabla G)=\delta_y(x)\delta_0(z)$ in three dimensions, with decay at infinity. The permittivity $\eps(x)$ is independent of $z$. Our axial Fourier convention is
\begin{equation}
 \begin{aligned}
 G(x,z;y,0)&=\frac1{2\pi}\int_{\R}\ee^{ikz}\widehat G_k(x,y)\dd k,\\
 [-\nabla_x\cdot\eps\nabla_x+\eps k^2]\widehat G_k&=\delta_y.
 \end{aligned}
 \label{eq:fourier}
\end{equation}
Writing $q=|k|$, the homogeneous transverse equation away from the source and interfaces is $(-\Delta_x+q^2)v=0$. The Fourier Green function depends on $k$ only through $q$. Unlike the Laplace equation ($q=0$), it is not invariant under conformal maps: on pulling back by $f$, the zero-order coefficient becomes $q^2|f'|^2$. A boundary representation is thus preferable for treating any $q>0$ and general offset interfaces.

Define the free-space kernel $\Phi_q(x,y)=K_0(q|x-y|)/(2\pi)$, where $K_0$ is the modified Bessel function of the second kind. It satisfies $(-\Delta_x+q^2)\Phi_q(x,y)=\delta_y(x)$ for $q>0$. For a source in the film we seek
\begin{equation}
 \begin{aligned}
 \widehat G_k(x,y)&=\frac{\Phi_q(x,y)}{\eps_f}
 +\sum_{j=1}^2(S_j^q\sigma_j)(x),\\
 (S_j^q\sigma_j)(x)&=\int_{\Gamma_j}\Phi_q(x,t)\sigma_j(t)\dd s_t.
 \end{aligned}
 \label{eq:rep}
\end{equation}
Here $\dd s_t$ denotes the arc-length measure on the integration curve,
and the unknown density $\sigma_j=\sigma_j(\cdot;y,q)$ is supported on $\Gamma_j$.
Its source and wavenumber dependence is suppressed when no confusion is possible.
The single-layer potential is continuous across each interface. For the normal
derivative, define the boundary operator with target interface $i$ and source
interface $j$ by
\begin{equation}
 \begin{aligned}
 (K_{ij}^*\sigma_j)(x)
 &=\int_{\Gamma_j} n_i(x)\cdot\nabla_x\Phi_q(x,t)\,
 \sigma_j(t)\dd s_t,\\
 &\hspace{20mm}x\in\Gamma_i,\quad i,j\in\{1,2\}.
 \end{aligned}
 \label{eq:Kij}
\end{equation}
The dependence on $q$ is implicit in $K_{ij}^*$. In particular,
$K_{ij}^*:H^{-1/2}(\Gamma_j)\to H^{-1/2}(\Gamma_i)$.
For smooth curves the self-interface kernel ($i=j$) extends continuously to the
diagonal (see Sec.~4.3), whereas the cross-interface kernels ($i\ne j$) are smooth.

Let $\partial_{n_i}^{-}$ and $\partial_{n_i}^{+}$ denote the derivative traces
taken from the enclosed and the exterior side of $\Gamma_i$, respectively,
both in the same direction $n_i$. The single-layer jump relations read
\[
 \partial_{n_i}^{\pm}S_j^q\sigma_j
 =K_{ij}^*\sigma_j\mp\tfrac12\delta_{ij}\sigma_i,
\]
where $\delta_{ij}$ is the Kronecker delta (the jump term is present only when
$j=i$). Thus with $h_i=\eps_f^{-1}\partial_{n_i}\Phi_q(\cdot,y)|_{\Gamma_i}$,
\[
 \partial_{n_i}^{\pm}\widehat G_k
 = h_i+\sum_{j=1}^2K_{ij}^*\sigma_j\mp\tfrac12\sigma_i.
\]
In particular $\partial_{n_i}^{-}\widehat G_k-
\partial_{n_i}^{+}\widehat G_k=\sigma_i$, fixing the sign convention.

Let $(\eps_{1,-},\eps_{1,+})=(\eps_-,\eps_f)$ and
$(\eps_{2,-},\eps_{2,+})=(\eps_f,\eps_+)$ be the permittivities on the
respective sides of the two curves. Imposing
$\eps_{i,-}\partial_{n_i}^{-}\widehat G_k=
\eps_{i,+}\partial_{n_i}^{+}\widehat G_k$ gives, on $\Gamma_i$,
\begin{equation}
 \begin{aligned}
 &\frac{\eps_{i,-}+\eps_{i,+}}2\sigma_i\\
 &\quad+(\eps_{i,-}-\eps_{i,+})\left(h_i+\sum_{j=1}^2K_{ij}^*\sigma_j\right)=0,\\
 &h_i(x;y,q)=\frac{n_i(x)\cdot\nabla_x\Phi_q(x,y)}{\eps_f},
 \quad x\in\Gamma_i.
 \end{aligned}
 \label{eq:undiv}
\end{equation}
For nonzero contrasts these two equations form the second-kind system
$\mathcal A_q\boldsymbol\sigma=-\mathbf h_q(y)$ on the product space
$\mathcal H=H^{-1/2}(\Gamma_1)\oplus H^{-1/2}(\Gamma_2)$, where
$\boldsymbol\sigma=(\sigma_1,\sigma_2)^{\mathsf T}$ and
$\mathbf h_q(y)=(h_1(\cdot;y,q),h_2(\cdot;y,q))^{\mathsf T}$.
The blocks are
\begin{equation}
 \begin{aligned}
 \mathcal A_q&=\begin{pmatrix}\lambda_1 I_1+K_{11}^*&K_{12}^*\\K_{21}^*&\lambda_2 I_2+K_{22}^*\end{pmatrix},\\
 \lambda_i&=\frac{\eps_{i,-}+\eps_{i,+}}{2(\eps_{i,-}-\eps_{i,+})}.
 \end{aligned}
\end{equation}
Here $I_i$ is the identity on $H^{-1/2}(\Gamma_i)$.
For vanishing contrast Eq.~\eqref{eq:undiv} sets the corresponding density to
zero; its row and column are then omitted instead of using the singular contrast
parameter $\lambda_i$. The remaining diagonal multipliers are nonzero, and for
smooth disjoint interfaces the integral blocks are compact on $\mathcal H$.
A solution of the homogeneous system generates a continuous, flux-matched,
decaying potential $v$. Integration by parts over the three regions cancels
the flux terms at the interfaces, so
$\int_{\R^2}\eps(x)(|\nabla_x v|^2+q^2|v|^2)\dd x=0$.
Positivity of the permittivities and $q>0$ imply $v=0$; the jumps then give
$\boldsymbol\sigma=0$. The Fredholm alternative gives invertibility on the active
interface space for each $q>0$. Uniform conditioning in $q$, contrast and distance between boundaries is not implied by this argument.

For a fixed source $y$ let $\mathcal P_q(y)=\mathbf h_q(y)\in\mathcal H$
denote its incident-trace vector. Let $\mathcal R_q(x)$ denote the evaluation
functional $\mathcal R_q(x)\boldsymbol\sigma
=\sum_{j=1}^2(S_j^q\sigma_j)(x)$ at a transverse observation point $x$
strictly inside the film. The polarization Green kernel is
\begin{equation}
 \boxed{\widehat G_k^{\rm pol}(x,y)
 =-\mathcal R_q(x)\mathcal A_q^{-1}\mathcal P_q(y).}
 \label{eq:factor}
\end{equation}
If a contrast vanishes, the vectors and functionals in Eq.~\eqref{eq:factor} are restricted to the active interfaces. The source $y$ appears only in $\mathcal P_q(y)$, and the observation
point $x$ only in $\mathcal R_q(x)$. One boundary factorization per $q$ is
therefore reused for every source and observation point. Equation~\eqref{eq:factor} also permits transverse integration of the source and observation maps before applying the inverse. Reciprocity, $\widehat G_k(x,y)=\widehat G_k(y,x)$, follows from the symmetric divergence-form operator.

\section{Regularization and effective interaction}
The inverse Fourier transform of the first term in Eq.~\eqref{eq:rep} is the exact homogeneous Coulomb term. Thus
\begin{equation}
 \begin{aligned}
 G(x,z;y,0)&=\frac{1}{4\pi\eps_f\sqrt{|x-y|^2+z^2}}\\
 &\quad+\frac1\pi\int_0^\infty\cos(kz)\widehat G_k^{\rm pol}(x,y)\dd k.
 \end{aligned}
 \label{eq:regular}
\end{equation}
We denote the second term by $G^{\rm pol}(x,z;y,0)$. It is smooth at coincidence for points strictly inside the film. No numerical subtraction of two infinite values is needed. Smoothness is not uniform as the source approaches an interface. The low-$q$ total Green function has the universal logarithmic singularity $-\log(qR)/(2\pi\eps_+)$ up to a bounded term. Subtracting $K_0(qR)/(2\pi\eps_+)$ from the total kernel and restoring its inverse transform $1/(4\pi\eps_+\sqrt{R^2+z^2})$ is useful in FFT inversion; the finite part must also be retained. In differences at fixed exterior medium the logarithmic term cancels. In direct quadrature of Eq.~\eqref{eq:regular} we instead integrate the logarithmic endpoint using $k=k_1v^2$, $0<v<1$. The boundary solver is evaluated only at positive $q$; it does not solve the $q=0$ transmission problem directly.

For the electron and hole, let $w_e(s,u)$ and $w_h(s',u')$ be prescribed
normal probability weights, including the appropriate volume Jacobian.
For each fixed intrinsic coordinate $s$, $\int_{-d/2}^{d/2}w_e(s,u)\dd u=1$,
and analogously for the hole. Both normal integrations below run over
$[-d/2,d/2]$. The subscript $e$ or $h$ here labels the carrier, not an
interface. Write $z$ for the electron--hole axial separation.
The effective Green function is
\begin{equation}
 \begin{split}
 \overline G(s,s',z)={}&\iint w_e(s,u)w_h(s',u')\\
 &\times G\big(\gamma(s)+un(s),z;\\
 &\qquad \gamma(s')+u'n(s'),0\big)\dd u\dd u'.
 \end{split}
 \label{eq:average}
\end{equation}
For example, the planar Coulomb part for uniform weights contains the dimensionless integral, with $r$ the lateral distance in units of $d$,
\begin{equation}
 2\int_0^1\frac{1-v}{\sqrt{r^2+v^2}}\dd v
 =2[\operatorname{arsinh}(1/r)-\sqrt{1+r^2}+r].
\end{equation}
Its short-distance behavior is $2\log(2/r)-2+O(r)$, and thus differs from the empirical $\lambda/r$ fit in Eq.~(9) of Ref.~\cite{fr}. This is a planar consistency check, in agreement with the known logarithmic singularity after transverse averaging \cite{florez}.

The polarization energy of a carrier $\alpha\in\{e,h\}$, with charge magnitude $e>0$, is
\begin{equation}
 \begin{split}
 \Sigma_\alpha(s)={}&\frac{e^2}{2}\int w_\alpha(s,u)\\
 &\times G^{\rm pol}(X(s,0,u);X(s,0,u))\dd u.
 \end{split}
\end{equation}
This average of the point-carrier image energy differs from the self-energy of a classically smeared charge. For a sharp dielectric interface the transverse profile must vanish sufficiently rapidly at the boundary for the average to be finite. The frozen-profile model used below is not a self-consistent transverse electronic calculation. The electrostatic part of the exciton Hamiltonian is $V=\Sigma_e(s_e)+\Sigma_h(s_h)-e^2\overline G(s_e,s_h,z)$; the homogeneous self-energy is omitted. For two midpoint carriers, let $p_e=\gamma(s_e)$ and $p_h=\gamma(s_h)$
be their transverse positions. Let $\delta$ denote deformed minus
circular values at fixed intrinsic coordinates $(s_e,s_h,z)$, so the
transverse positions in each kernel are evaluated on its own curve.
With $\delta G^{\rm pol}(p,p)$ denoting the diagonal at $(p,0)$ and
$\delta G(p_e,p_h,z)$ the difference of $G(p_e,z;p_h,0)$,
the shape-induced correction is
\begin{equation}
 \begin{aligned}
 \delta U&=\frac{e^2}{2}[\delta G^{\rm pol}(p_e,p_e)+\delta G^{\rm pol}(p_h,p_h)]\\
 &\quad-e^2\delta G(p_e,p_h,z).
 \end{aligned}
 \label{eq:neutral}
\end{equation}
A positive $\delta U$ raises the electrostatic energy of the neutral pair relative to the circular geometry. A change in the mutual attraction alone need not have the same sign as the change in the total neutral-pair energy.

\section{Circular reference and numerical validation}
\subsection{Analytical reference}
For $a=R-d/2$, $b=R+d/2$, write $x=(\rho,\theta)$ and
$y=(\rho',\theta')$ in polar coordinates. Expand
$\widehat G_k=(2\pi)^{-1}\sum_{m\in\mathbb Z}
\ee^{im(\theta-\theta')}g_m(\rho,\rho';q)$.
The source radius is $\rho'\in(a,b)$. The radial Green satisfies
\begin{equation}
 -\partial_\rho(\rho\eps\partial_\rho g_m)+\eps(q^2\rho+m^2/\rho)g_m=\delta(\rho-\rho').
\end{equation}
Matching the regular interior and decaying exterior Bessel solutions gives, in the shell,
\begin{align}
 \begin{aligned}
 U_m(\rho)&=I_m(q\rho)+A_m K_m(q\rho),\\
 V_m(\rho)&=K_m(q\rho)+B_m I_m(q\rho),
 \end{aligned}\\
 \begin{aligned}
 A_m&=\frac{(1-c_-)I_m'(qa)}{c_-I_m'(qa)K_m(qa)/I_m(qa)-K_m'(qa)},\\
 B_m&=\frac{(c_+-1)K_m'(qb)}{I_m'(qb)-c_+K_m'(qb)I_m(qb)/K_m(qb)},
 \end{aligned}
\end{align}
where $I_m,K_m$ are modified Bessel functions, $c_\pm=\eps_\pm/\eps_f$ and primes differentiate their full argument. With $\rho_<=\min(\rho,\rho')$ and $\rho_>=\max(\rho,\rho')$ in the shell, the Wronskian gives
\begin{equation}
 \begin{aligned}
 g_m&=\frac{U_m(\rho_<)V_m(\rho_>)}{\eps_f(1-A_mB_m)},\\
 g_m^{\rm pol}&=g_m-\frac{I_m(q\rho_<)K_m(q\rho_>)}{\eps_f}.
 \end{aligned}
 \label{eq:bessel}
\end{equation}
The latter difference is evaluated algebraically by expanding the numerator, using logarithmic Bessel amplitudes and ratio recurrences. This recovers the circular transmission theory of Ref.~\cite{ktg}. In the mode $m=0$ the finite part after subtracting $K_0(qR)/\eps_+$ as $q\downarrow0$ is $\log(R/b)/\eps_++\log(b/\rho_>)/\eps_f$. For nonzero $m$ the zero-wavenumber reference uses radial powers.

\subsection{Circular-tube calculations in previously studied configurations}
\begin{figure*}[t]\centering\includegraphics[width=\linewidth]{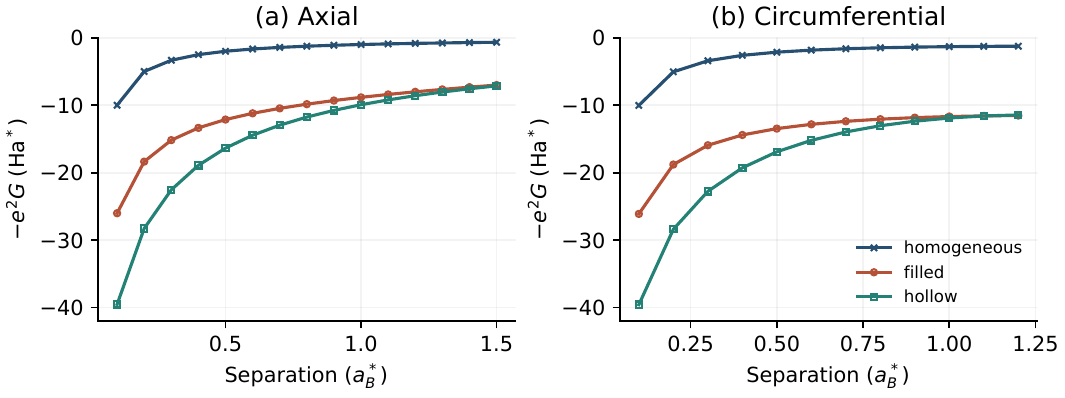}\caption{Independent calculation of the interaction for the three dielectric configurations of Kammerlander et al.\ \cite{ktg}, Fig.~2, in their effective atomic units. Symbols are our calculation samples, not digitized source data.}\label{fig:ktg}\end{figure*}

Figure~\ref{fig:ktg} presents our calculations for the parameter settings of Ref.~\cite{ktg}, their Fig.~2: $D=0.8a_B^*$, $d=0.1a_B^*$ and three dielectric configurations (homogeneous, filled, hollow). The shell permittivity sets the unit; in the filled case $c_-=1,c_+=0.1$, and in the hollow case $c_-=c_+=0.1$. The Coulomb part is restored analytically and the smooth polarization part is summed and integrated. The symbols and curves represent our calculations only. We have not located numerical arrays for the published figures; digitization of the plots would not support a comparison at the precision of our refinement tests. At $z=a_B^*,s=0$, the three dimensionless interaction energies are $-1.000$, $-8.833$, $-9.927$ (effective Hartrees). Changing the azimuthal truncation from 160 to 256, the quadrature from 24 to 48 nodes per interval and the cutoff from 240 to 320 inverse Bohr radii changes the sampled energies by at most $8.0\times10^{-5}$ effective Hartree. This is an internal numerical refinement test, not a validation against published data. We also consider one ground-state configuration studied in Fig.~3 of Ref.~\cite{ktg}: an InAs tube of carrier-layer diameter $D=2R=20$ nm and dielectric shell thickness 10 nm, with $m_e=0.026m_0$, $m_h=0.33m_0$ and relative shell permittivity 14.6. The midpoint relative Hamiltonian was solved by FFT collocation with the axial tail subtraction of Sec.~3. The homogeneous and vacuum-surrounded hollow configurations give binding energies of 7.10 and 53.91 meV, respectively, at axial box $64a_B^*$ ($N_z=4096$, $N_\theta=128$). At fixed box $32a_B^*$, doubling both spatial resolutions changes the hollow result by 0.0011 meV; increasing the box from $32a_B^*$ to $64a_B^*$ at the coarser spacing changes it by 0.056 meV. These are our own computed values. No quantitative agreement with the published spectrum is claimed.

\subsection{Boundary solver}
The boundary system is discretized by a periodic Nystr\"om trapezoidal rule with $N$ points on each interface and the geometric arc-length weights. For a target $x\in\Gamma_i$ and a source node $t\in\Gamma_j$, the
kernel in Eq.~\eqref{eq:Kij} is
\[
 -\frac{qK_1(q|x-t|)}{2\pi|x-t|}
 n_i(x)\cdot(x-t).
\]
Only for $i=j$ is a diagonal limit needed: it is $-\kappa_i(x)/(4\pi)$,
where $\kappa_i=\kappa/(1+u_i\kappa)$ is the curvature of the offset
interface and $u_1=-d/2$, $u_2=d/2$. This sign follows from
$n_i(x)\cdot(x-t)=\kappa_i(x)|x-t|^2/2+o(|x-t|^2)$.
The quadrature weights are attached to the integration nodes on $\Gamma_j$. The diagonal extension leaves a term proportional to $\kappa_i q^2 r^2\log r$ ($r$ the chord), consistent with third-order trapezoidal convergence at fixed $q$ for smooth curves. Higher-order singular quadratures are available \cite{hao}. Off-diagonal blocks are regular for disjoint boundaries, but nearly singular integration may be required when the gap is comparable to the node spacing. Dense LU is reused for the multiple source columns. For $2N$ boundary unknowns, storage is $O(N^2)$, factorization costs $O(N^3)$ and the triangular solves cost $O(N^2P)$ for $P$ carrier locations per wavenumber. For the flattened example of Sec.~5.2, assembly, factorization, solution and Green-kernel reconstruction over 48 positive axial nodes ($N=256$, $P=64$) took about 1.2 s; over 64 nodes ($N=512$, $P=96$) they took about 6.7 s on one thread of an Intel Xeon Platinum 8573C. These indicative kernel timings exclude geometry preparation and observable accumulation; the timing script is supplied. The dense implementation is intended for moderate $N$, not linear scaling.

For $R=5$ nm, $d=0.65$ nm, relative film permittivity $1+9/d_{\rm nm}$, vacuum surroundings, $q=1$ nm$^{-1}$ and two midpoint charges separated by 3 nm in arc length, the exact circular value of $\eps_0\widehat G_k$ is 0.001954036761. Table~\ref{tab:bie} shows a refinement test of the boundary calculation. An additional independent four-by-four mode-matching calculation (60-digit arithmetic; supplied validation script) reproduces the circular value. For real-space inversion, an independent Fourier--Bessel calculation ($|m|\le400$) and the $N=512$ boundary solver agree on the midpoint circular polarization self-energy (315.83993 meV) to $1.9\times10^{-5}$ meV, and on the sampled mutual polarization energies to $3.8\times10^{-5}$ meV. They use the same axial quadrature, so this is not an independent test of the quadrature itself. Simultaneous axial refinement and cutoff extension changed the mutual polarization energies by at most 0.0015 meV on the sampled shapes; boundary refinement from 256 to 512 changed the sampled neutral-pair differences by at most 0.012 meV. These tests are empirical, not global estimates.
\begin{table*}[t]\centering\caption{Circular Fourier Green function: boundary refinement at fixed $q$ and separation.}\label{tab:bie}\begin{tabular}{rrr}\toprule $N$&$\eps_0\widehat G_k$&Relative difference from Fourier--Bessel\\\midrule 128&0.001954913090&$4.48\times10^{-4}$\\256&0.001954039300&$1.30\times10^{-6}$\\512&0.001954037051&$1.48\times10^{-7}$\\1024&0.001954036797&$1.85\times10^{-8}$\\\bottomrule\end{tabular}\end{table*}

An independent quadratic finite-element calculation of the regularized Green function at $q=1$ nm$^{-1}$, supplied with the validation scripts, also tests a noncircular section ($\eta=0.25$, see below). It solves the divergence-form equation for $u=\widehat G_k-\Phi_q/\eps_f$ on an interface-fitted mesh, with right-hand side $-\int (\eps-\eps_f)(\nabla\Phi_q\cdot\nabla v+q^2\Phi_q v)/\eps_f$ in the weak formulation. With outer truncation radius 25 nm and interface spacing 0.025 nm, the major-axis source and target displaced 3 nm in arc length give $\eps_0\widehat G_k=0.00197694$, versus 0.00197688 for the boundary method ($N=1024$). The differences from the circle are $2.287\times10^{-5}$ and $-9.38\times10^{-6}$ at the major and minor vertices, versus $2.285\times10^{-5}$ and $-9.35\times10^{-6}$ with boundary integrals. The diagonal polarization kernels agree within approximately $6\times10^{-6}$ relative. These independent validation results are from the supplied finite-element run, not a uniform error bound for other $q$ or narrow gaps.

\section{Application to noncircular sections}
Unless otherwise stated, the illustrative parameters in this section are $R=5$ nm, $d=0.65$ nm, $\eps_f/\eps_0=1+9/d_{\rm nm}=14.846$, and vacuum inside and outside, where $\eps_0$ is the vacuum permittivity and $d_{\rm nm}=d/(1\,\mathrm{nm})$. These are representative of a scalar WSe$_2$-inspired model, not independent measurements of its dielectric tensor. Carrier coordinates are on the midsurface. In comparing equal-perimeter shapes, all material parameters are fixed.
\subsection{Elliptical cross section}
\begin{figure*}[t]\centering\includegraphics[width=\linewidth]{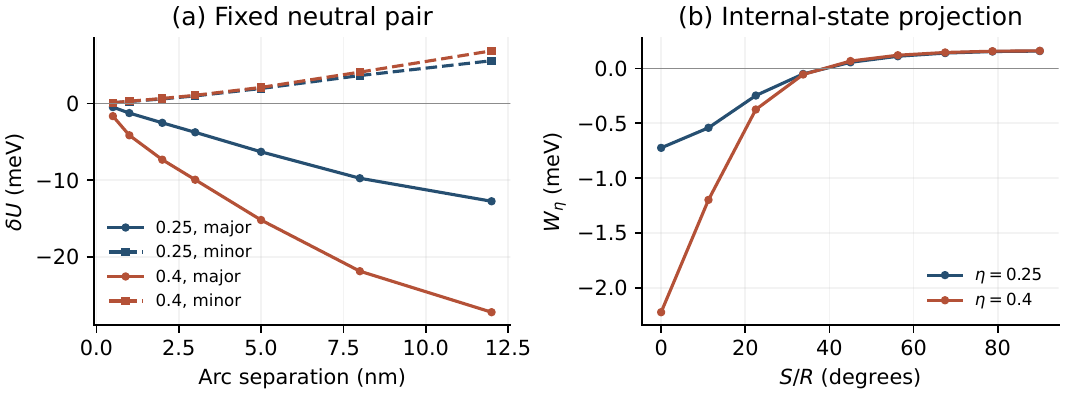}\caption{Equal-perimeter ovalization. (a) Neutral-pair energy correction for carriers at equal axial position, placed symmetrically about each of two symmetry midpoints. (b) Effective perturbing potential after projection on the circular internal ground state (equal masses, midpoint carriers). Lines connect computed samples. Panel (a) is not an exciton eigenvalue.}\label{fig:ellipse}\end{figure*}

An ellipse of semiaxes proportional to $1+\eta$ and $1-\eta$ is rescaled to perimeter $2\pi R$, and its boundaries are the normal offsets by $\pm d/2$. The boundaries are not confocal ellipses. We evaluate Eq.~\eqref{eq:neutral} at the two symmetry vertices for an electron and hole symmetrically placed around a chosen intrinsic midpoint $S$. Figure~\ref{fig:ellipse}(a) shows that the neutral-pair energy relative to the circular tube decreases near the high-curvature major-axis vertex and increases near the low-curvature minor-axis vertex for the sampled azimuthal separations. At $\eta=0.25$ and arc separation 3 nm, the correction is $-3.75$ meV at the major vertex and $+1.00$ meV at the minor vertex. At the major vertex the change consists of $-1.74$ meV from shortening of the Euclidean chord (direct Coulomb term), $-1.86$ meV from mutual polarization and $-0.16$ meV from the two self-energies (rounding accounts for the sum). Thus nearly half the correction is already present in a homogeneous medium. For two carriers at that vertex separated axially by 3 nm, the total correction is only $-0.65$ meV. The effect therefore depends on orientation as well as local position.

A useful coincidence check follows from the chord--arc expansion at midpoint $S$: for small arc separation $\ell$, $|p_e-p_h|^2=\ell^2-\kappa(S)^2\ell^4/12+O(\ell^6)$. The difference of the direct Coulomb interactions vanishes continuously at coincidence. The polarization part of Eq.~\eqref{eq:neutral} also vanishes there by neutrality and continuity. This avoids assigning an arbitrary value to a singular individual interaction when computing a shape difference.

\subsection{Flattened cross section and the planar bilayer limit}
For large deformation we use a racetrack of two straight segments and rounded ends, with the piecewise curvature smoothed by a periodic Gaussian convolution. Integration of the tangent angle produces a unit-speed closed curve with central symmetry and total curvature $2\pi$. The cap length is adjusted to preserve the specified central midsurface separation $h$. For $R=5$ nm and $h=1.5$ nm the computed minimum radius of curvature is 0.741 nm, larger than $d/2$, and the convex normal offsets are embedded. This is a mathematical geometry representative of flattening, not a relaxed atomic structure. In the central region the facing inner interfaces of the two walls are separated by $h-d$. At $h-d=0.85$ nm, the midsurface sampling step is 0.123 nm for $N=256$ and 0.0614 nm for $N=512$ (maximum interface weights 0.177 and 0.088 nm). For the actual row-normalized Nystr\"om matrix, the measured two-norm condition numbers at $q=0.001,\,0.09745,\,0.5355,\,1,\,8$ nm$^{-1}$ are 26.53, 20.55, 9.15, 4.50 and 1.18 at $N=512$, with similar values for $N=256$. Together with the matched-node refinement below, these tests indicate moderate conditioning and adequate resolution for the sampled configuration. They do not establish an independent volume-method benchmark for the racetrack or a uniform close-gap estimate.

An independent planar benchmark is obtained by Fourier transforming in both directions along two infinite slabs with identical dielectric surroundings. Write $p$ for the transverse in-plane wavenumber and $Q=\sqrt{k^2+p^2}$ for the magnitude of the two-dimensional Fourier variable. In this planar benchmark, indices 1 and 2 label the two film midplanes, not the dielectric interfaces $\Gamma_i$ of the tube. The input admittance of a slab of permittivity $\eps_f$ and thickness $d/2$, terminated by admittance $Y$, is
\begin{equation}
 \mathcal Y_Q(Y)=\eps_f\frac{Y+\eps_f\tanh(Qd/2)}{\eps_f+Y\tanh(Qd/2)}.
\end{equation}
In the even ($+$) and odd ($-$) sectors of the two-wall response, the midplane symmetry conditions give
\begin{align}
 \begin{aligned}
 Y_{\rm out}&=\mathcal Y_Q(\eps_+),\\
 Y_+&=\mathcal Y_Q\!\left(\eps_+\,\tanh\!\left[\tfrac{Q(h-d)}{2}\right]\right),
 \end{aligned}\\
 \begin{aligned}
 Y_-&=\mathcal Y_Q\!\left(\eps_+\,\coth\!\left[\tfrac{Q(h-d)}{2}\right]\right),\\
 G_\pm(Q)&=\frac1{Q(Y_{\rm out}+Y_\pm)}.
 \end{aligned}
\end{align}
Consequently $G_{11}=(G_++G_-)/2$ and $G_{12}=(G_+-G_-)/2$. The $k$-resolved cross-wall Green function at aligned points of the two plane mid-surfaces is
\begin{equation}
 \widehat G_k^{\rm bi}(0,h)=\frac1\pi\int_0^\infty G_{12}(\sqrt{k^2+p^2})\dd p.
 \label{eq:planebench}
\end{equation}
The corresponding polarization diagonal uses $G_{11}(Q)-1/(2\eps_f Q)$ in the integrand. This subtraction is necessary for the diagonal, but not for the cross-wall kernel.
\begin{figure*}[t]\centering\includegraphics[width=\linewidth]{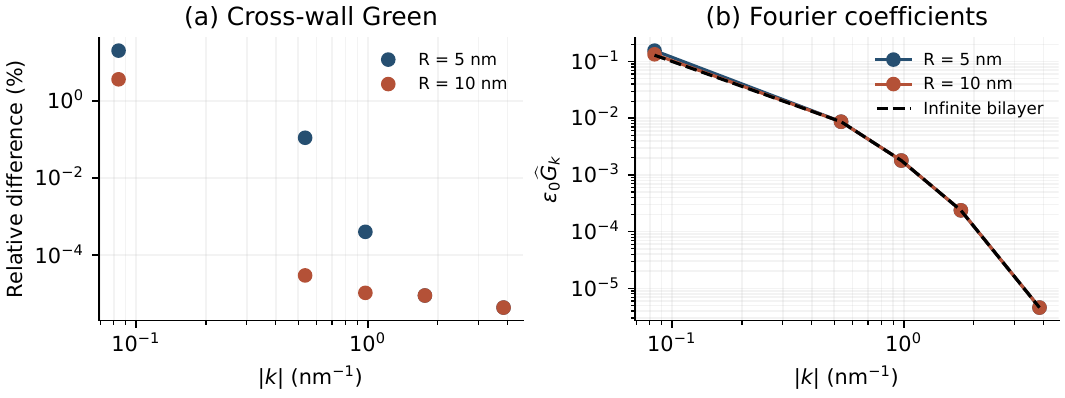}\caption{Flattened tube versus planar bilayer at $h=1.5$ nm. (a) Absolute relative difference of the aligned cross-wall kernel. (b) Fourier coefficients. The $R=5,10$ nm data use matched axial nodes and $N=256,512$ boundary points per interface respectively. Values below the numerical resolution should not be read as certified accuracy.}\label{fig:bilayer}\end{figure*}

Figure~\ref{fig:bilayer} compares the central cross-wall Green function from the boundary solver with Eq.~\eqref{eq:planebench}. At $k=0.08388$ nm$^{-1}$ the relative differences are 20.53\% ($R=5$ nm) and 3.69\% ($R=10$ nm). At $k=0.5355$ nm$^{-1}$ they are 0.112\% and $3.0\times10^{-5}$\%, respectively; the latter is near the numerical resolution. At the identical node $k=0.09744676$ nm$^{-1}$ the cross-wall excess is 18.12817\% for $N=256$ and 18.12814\% for $N=512$, separating the geometric correction from boundary resolution. The midpoint image energy is 292.01 meV for the smaller flattened tube, 279.35 meV for the larger tube, compared with 272.87 meV for the infinite planar bilayer. These finite-size differences show that the local planar approximation can be inadequate for single-carrier polarization energies, owing to the long-wavelength contribution. No uniform asymptotic rate or near-contact convergence theorem is claimed. The single-carrier correction does not directly imply an optical shift: for a fixed intrawall pair at the centre of a straight wall with axial separation $z$, the bare term is identical in the two geometries and
\[
 \delta U(z)=\frac{e^2}{\pi}\int_0^\infty[1-\cos(kz)]\,
 (\widehat G^{\rm pol}_{k,\rm tube}-\widehat G^{\rm pol}_{k,\rm bi})\dd k
\]
where both transverse arguments coincide at the wall midpoint. Thus the long-wavelength contribution cancels quadratically as $kz\to0$. At $z=1.2$ nm, this fixed-pair correction is only 0.1625 meV for $R=5$ nm, compared with a single-carrier self-energy difference of 19.129 meV (0.0176 and 6.463 meV respectively for $R=10$ nm). For $R=5$ nm, doubling $N$ from 256 to 512 changes the pair correction by 0.00016 meV on the same axial nodes; increasing the panel quadrature from 8 to 12 nodes changes it by less than $10^{-7}$ meV at cutoff 48 nm$^{-1}$. This is a fixed axial-pair diagnostic, not an exciton eigenvalue. Absolute image energies themselves are sensitive to the adopted isotropic slab parameters.

\section{Implications for excitonic states}
The circular and elliptical calculations below use the tubular model; the subsequent bilayer and supported-fold calculations use its locally planar reference to assess screening effects without claiming a spectrum of the connected flattened tube or a full substrate-coupled curved geometry.
\subsection{Circular and elliptic models}
Let $m_e,m_h$ be the carrier masses, $M=m_e+m_h$ and $\mu=m_em_h/M$ the reduced mass. At zero axial and angular centre-of-mass momentum on the circle, with $\theta=(s_e-s_h)/R$ the relative angle and $z=z_e-z_h$, the relative kinetic operator is $-\hbar^2(R^{-2}\partial_\theta^2+\partial_z^2)/(2\mu)$. We compare three electrostatic models: midpoint carriers in the finite shell (A); carriers with prescribed normal probability $w=2\cos^2(\pi u/d)/d$ in the same shell (B); and the ideal sheet (C), with matched excess surface susceptibility $\chi_s=d(\eps_f-\eps_+)$. For the symmetric surrounding medium the circular sheet coefficient is
\begin{equation}
 \begin{aligned}
 (g_m^{\rm sheet})^{-1}
 &=R\eps_+q\left(\frac{I_m'(qR)}{I_m(qR)}-\frac{K_m'(qR)}{K_m(qR)}\right)\\
 &\quad+R\chi_s(q^2+m^2/R^2).
 \end{aligned}
\end{equation}
The scalar midpoint kinetic coefficient is kept fixed in this comparison. The frozen profile is illustrative, with no carrier leakage into the surrounding dielectric; a different profile can change the binding. With $\mu=0.20m_0$, the archived FFT calculations at $R=5$ nm, axial box 320 nm, $N_\theta=512$, $N_z=2048$ and 48 radial quadrature nodes give Table~\ref{tab:states}. At fixed $L=160$ nm, refining $\Delta z$ from 0.156 to 0.039 nm and doubling angular resolution changes the $1s$ binding by 0.086 meV in model A and less than 0.002 meV in B and C. The axial Fourier spacing is $2\pi/L$ (0.0393 and 0.0196 nm$^{-1}$ for $L=160$ and 320 nm); the zero mode uses the circular finite part or radial-power limit, as appropriate. The finite-box drift is separate from grid refinement. In particular the midpoint ground binding at axial lengths 80, 160, 320 nm changes from 508.535 to 506.457 to 506.098 meV at fixed nominal resolution in the earlier box test. Sampling distinct transverse positions softens the short-range attraction compared with the midpoint model and reduces the computed $1s$ binding. The sheet model instead changes the dielectric response itself: its slightly larger ground-state binding here is specific to matching the excess surface susceptibility, not a general ordering of sheet and slab energies. The internal transition energy decreases by about 19 meV under transverse averaging, a sensitivity to the assumed normal probability profile. This is predominantly a finite-profile correction, not a demonstrated curvature-specific contribution. A sub-meV odd-state splitting is not reported as a converged material prediction.
\begin{table*}[t]\centering\caption{Illustrative circular binding and internal transition energies (meV). $p_z$ denotes the lowest state odd in the axial relative coordinate.}\label{tab:states}\begin{tabular}{lrrr}\toprule &A: midpoint&B: averaged&C: sheet\\\midrule $1s$ binding&506.12&487.12&509.82\\$p_z$ binding&279.04&278.76&292.29\\$1s\to p_z$ transition&227.08&208.35&217.53\\\bottomrule\end{tabular}\end{table*}

For arbitrary shape, after axial centre-of-mass separation, the intrinsic midpoint kinetic energy is
\begin{equation}
 T=-\frac{\hbar^2}{2m_e}\partial_{s_e}^2-\frac{\hbar^2}{2m_h}\partial_{s_h}^2-\frac{\hbar^2}{2\mu}\partial_z^2.
\end{equation}
We retain only the intrinsic kinetic operator and electrostatic energy for the shape comparison. In the quantum thin-layer limit for an isotropic effective mass, strong normal confinement would also generate the extrinsic single-particle term $V_{\rm g}(s)=-\hbar^2\kappa(s)^2/(8m)$ \cite{dacosta}. This term does not follow from the intrinsic metric alone. Its applicability to an atomically thin crystalline semiconductor is model dependent; strain-induced band-edge shifts, orbital hybridization, spin/valley structure and dynamical dielectric effects are likewise not included. Unlike a circular tube, the deformed problem does not separate azimuthal relative and centre-of-mass motion. A restricted projection for modest ovalization is useful to assess the scale of the effect. For equal masses ($M=0.8m_0$, $\mu=0.2m_0$), write $S=(s_e+s_h)/2$ for the intrinsic centre coordinate and $r=(s_e-s_h,z)$ for the relative coordinates. The normalized circular internal ground state $\psi_{1s}(r)$ defines
\begin{equation}
 \begin{aligned}
 W_\eta(S)&=\langle\psi_{1s},\delta U_\eta(S,\cdot)\psi_{1s}\rangle,\\
 H_{\rm CM}&=-\frac{\hbar^2}{2M}\partial_S^2+W_\eta(S).
 \end{aligned}
\end{equation}
The inner product is over one relative arclength period and the axial relative coordinate. The projection uses the periodic relative sector appropriate to even total angular momentum. It is not a full multichannel solution. Figure~\ref{fig:ellipse}(b) and Table~\ref{tab:cm} show a potential minimum at the high-curvature vertex. The ground energy shift is much smaller than the fixed-pair correction, owing to internal-state averaging and the centre-of-mass kinetic scale $\hbar^2/(2MR^2)=1.905$ meV. The two tested combined angular/axial grid refinements changed $W$ at sampled midpoints by less than 0.001 meV; independent quadrature, interpolation and internal-state truncation errors remain to be quantified. In particular, refinement of the nine centre samples and coupling to excited internal states have not been tested independently. Projecting the sum of the two thin-layer terms, relative to their constant circular value, onto the same $1s$ state gives potential ranges 8.66 and 25.52 meV for $\eta=0.25$ and 0.40 (equal masses $0.4m_0$). They exceed the electrostatic ranges by an order of magnitude. The density ratios in Table~\ref{tab:cm} are therefore responses to the electrostatic term alone, not material predictions of exciton localization.
\begin{table*}[t]\centering\caption{Electrostatic-only projected ground-state results for ovalization. Density ratio compares major and minor vertices; geometrical confinement and other one-body shifts are excluded.}\label{tab:cm}\begin{tabular}{rrrr}\toprule $\eta$&Potential range (meV)&Energy shift (meV)&Density ratio\\\midrule 0.25&0.883&$-0.091$&1.21\\0.40&2.385&$-0.311$&1.51\\\bottomrule\end{tabular}\end{table*}

\subsection{Quasi-bilayer at zero applied field}
The planar reference also provides an estimate of the effects of approaching walls on exciton binding. Using $\mu=0.20m_0$ and the scalar film parameters above, normalized two-dimensional Gaussian Ritz functions give the results in Table~\ref{tab:bi}. The optical shift is the sum of the two polarization self-energy changes plus the loss of intrawall binding, relative to an isolated film. The interwall exciton can be strongly bound, but it is less bound than the intrawall ground state in this symmetric planar model. This table is a benchmark, not a spectrum of the connected flattened tube. The Ritz binding energies change by less than 0.006 meV between the 24- and 32-function calculations at the listed finite separations. These are basis sensitivities, not absolute eigenvalue error estimates. The large changes of binding energy are largely compensated by the single-particle polarization energies, as in dielectric band-gap engineering \cite{raja,florian}. This demonstrates why both parts of the Green function are required for optical comparisons.
\begin{table*}[t]\centering\caption{Planar bilayer benchmark in vacuum (meV); isolated-film binding 491.87 meV. Both carriers on film midplanes.}\label{tab:bi}\begin{tabular}{rrrr}\toprule $h$ (nm)&Intrawall binding&Interwall binding&Intrawall optical shift\\\midrule 0.8&360.00&232.15&$-25.37$\\1.0&389.07&210.52&$-11.75$\\1.5&423.66&180.06&$-3.74$\\2.0&440.81&161.35&$-1.75$\\4.0&467.78&120.68&$-0.28$\\\bottomrule\end{tabular}\end{table*}

\subsection{Comparison with supported folded MoS$_2$}
For a material-specific check we use the MoS$_2$ parameters inferred from magnetoabsorption in hBN by Goryca et al.\ \cite{goryca}: $\mu=0.275m_0$, intrinsic RK length $r_0=3.4$ nm and environment parameter $\kappa_b=4.45$. A Gaussian Ritz calculation using their RK potential gives a binding energy of 220.18 meV and radius 1.233 nm, compared with 221 meV and 1.2 nm in Table I of the preprint of Ref.~\cite{goryca}. This reproduces a fitted spectroscopic model, not independent experimental validation. With a scalar slab of thickness 0.65 nm and relative permittivity $\eps_{f,r}=\eps_f/\eps_0=1+2r_0/d=11.462$, kept fixed across environments, the same calculation gives 265.47 meV. To use the measured binding as a calibration of the finite-slab model itself, we solve for $\eps_{f,r}$ at fixed $d$ and $\mu$ and obtain $\eps_{f,r}=14.375$ (40 Gaussian functions). The two conventions are not interchangeable; we use the calibrated value for the fold benchmark and retain the original value as a sensitivity test. This effective scalar fit absorbs part of the model error, including the assumed midpoint profile and neglected dielectric anisotropy and frequency dependence. It does not independently determine the perpendicular dielectric response.

Crowne et al.\ \cite{crowne} measured an approximately 90-meV A-exciton PL blueshift in folded MoS$_2$ on SiO$_2$/Si. Their AFM step heights of 0.90 nm at the monolayer edge and 1.85 nm at the fold edge motivate a nominal midplane separation of 0.95 nm; they do not establish the microscopic gap. We approximate the central folded region by two slabs separated by air, with the lower slab on a semi-infinite substrate. This locally planar benchmark is distinct from the suspended tube; it is not a direct simulation of the fold edge. We retain the MoS$_2$ parameters above and vary the substrate relative permittivity $\eps_{b,r}=\eps_b/\eps_0$ between 2.1 and 3.9 as sensitivity tests, without fitting the PL shift.

Writing $T_{a,t}(Y)=a(Y+a\tanh(Qt))/(a+Y\tanh(Qt))$ for a layer with relative permittivity $a$ and thickness $t$, terminated by relative admittance $Y$, put $T_1=T_{\eps_{f,r},d/2}$, $T_2=T_{\eps_{f,r},d}$, $T_3=T_{1,h-d}$. Let $G^{(i)}(Q)$ denote the diagonal planar Green function at the midplane of the reference, lower or upper film, with configuration label $i=\mathrm{ref},\mathrm{lower},\mathrm{upper}$. The dimensionless spectral functions $f_i(Q)=\eps_0 QG^{(i)}(Q)$ are
\begin{align}
 f_{\rm ref}&=[T_1(\eps_{b,r})+T_1(1)]^{-1},\\
 f_{\rm lower}&=[T_1(\eps_{b,r})+T_1(T_3(T_2(1)))]^{-1},\\
 f_{\rm upper}&=[T_1(1)+T_1(T_3(T_2(\eps_{b,r})))]^{-1}.
\end{align}
The reference is the unfolded supported film. Let $E_b^{(i)}>0$ be the intrawall binding energy in configuration $i$. At fixed bare band gap and masses the transition-energy shift relative to the reference is
\begin{equation}
 \delta E_X^{(i)}=\frac{e^2}{2\pi\eps_0}\int_0^\infty[f_i(Q)-f_{\rm ref}(Q)]\dd Q+E_b^{\rm ref}-E_b^{(i)}.
\end{equation}
The first term includes both carrier polarization energies. Increasing the Gaussian basis from 32 to 40 functions, the quadrature from 1000 to 1500 nodes and the cutoff from 150 to 200 nm$^{-1}$ changes the shifts by less than 0.002 meV on the sampled parameter grid of the original permittivity convention; recalibration at both resolutions changes the suspended-film bounds by at most 0.003 meV. The model uncertainty is far larger than this numerical sensitivity.
\begin{figure*}[t]\centering\includegraphics[width=.90\linewidth]{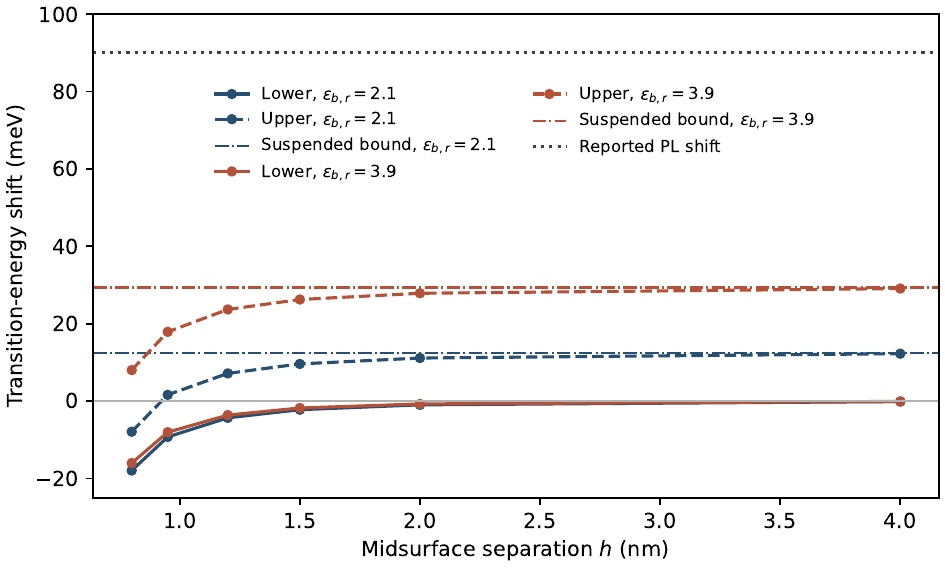}\caption{Electrostatic contribution to the intrawall transition shift of a supported folded MoS$_2$ film, relative to the unfolded film, with calibrated $\eps_{f,r}=14.375$. Dash-dotted lines indicate the suspended-film upper bounds. The line at 90 meV denotes the reported PL blueshift \cite{crowne}, not a measured dependence on separation or a wall-resolved observation.}\label{fig:fold}\end{figure*}

At $h=0.95$ nm, the calibrated lower-wall shifts are $-9.28$ and $-8.05$ meV, while upper-wall shifts are $+1.61$ and $+17.89$ meV for the two substrate choices. For comparison the original convention gave $-9.68$, $-8.34$ and $+3.84$, $+23.29$ meV respectively. The lower-wall sign admits a check independent of the numerical solver. Adding a region of greater permittivity at fixed source positions increases the Poisson quadratic form and decreases its inverse in form order. For a regularized neutral charge density $\rho$,
\begin{equation}
 \tfrac12\langle\rho,(G_{\rm fold}-G_{\rm ref})\rho\rangle\le0.
\end{equation}
Taking the difference with the same local Coulomb singularities and passing to point carriers strictly inside the unchanged lower film gives a nonpositive neutral-pair correction. The variational principle implies a nonpositive internal ground-state energy shift at fixed bare gap and kinetic operator. The same comparison with the unfolded supported film does not apply directly to the upper wall, whose substrate distance has changed. However, translate the upper slab to a fixed position and compare with a single suspended slab of identical parameters. The added lower slab and substrate have permittivities greater than vacuum, so the neutral-pair energy (and hence the ground energy) is no greater than that of the suspended slab. The upper-wall shift relative to the supported reference is therefore bounded above by the suspended-minus-supported shift for every $h>d$, at fixed bare gap and kinetic operator. The calibrated bounds are 12.47 and 29.34 meV for $\eps_{b,r}=2.1$ and 3.9, respectively. The corresponding bounds without binding-energy calibration ($\eps_{f,r}=11.462$) are 15.35 and 35.48 meV. Thus the quantitative shifts are sensitive to the scalar model parametrization, but neither convention accounts for the 90-meV observation. These are operator-order bounds within each stated static model, not assumptions of monotonicity in $h$.

The observed 90-meV blueshift is not quantitatively reproduced. The experiment is not wall-resolved, and the original interpretation involves exciton populations and recombination kinetics \cite{crowne}, which are absent from our static one-pair model. We do not infer a unique cause of the discrepancy. Interface contamination, anisotropy, interlayer electronic coupling, bending-induced band-edge shifts, exciton-density effects and dynamical screening have not been modeled. Galimov et al.\ \cite{split} studied much larger multiwall MoS$_2$ nanotubes with a racetrack geometry; their optical polariton splittings are not bare exciton energy shifts, and are used here only to motivate the racetrack geometry.

\subsection{Numerical sensitivity and model limitations}
Table~\ref{tab:sensitivity} collects the principal local numerical checks. The values are observed changes or differences on the specified tests, not certified error bars. In particular the physical model uncertainty (e.g., the transverse profile and dielectric tensor) is distinct from numerical convergence.
\begin{table*}[t]
\centering
\caption{Summary of numerical checks. All energy differences are in meV unless specified otherwise.}
\label{tab:sensitivity}
\small
\renewcommand{\arraystretch}{1.15}
\begin{tabular}{@{}>{\raggedright\arraybackslash}p{.22\linewidth}>{\raggedright\arraybackslash}p{.19\linewidth}>{\raggedright\arraybackslash}p{.25\linewidth}>{\raggedright\arraybackslash}p{.23\linewidth}@{}}
\toprule
Quantity & Observed change or difference & Test & Not covered\\
\midrule
Circular Fourier kernel & $1.85\times10^{-8}$ relative & $N=1024$ vs exact, fixed $q$ & Other modes and axial inversion\\
Elliptic diagonal polarization kernel & $\sim6\times10^{-6}$ relative & P2 finite elements vs boundary method at $q=1$ nm$^{-1}$ & Other modes and narrow gaps\\
Sampled real-space shape kernels & $0.0015$ mutual; $0.012$ neutral & Axial refinement/cutoff; $N=256\to512$, respectively & Uniform convergence\\
Flattened central cross-wall excess & $0.00003$ percentage points & $N=256\to512$, matched $q=0.09745$ nm$^{-1}$ & Independent racetrack solver\\
Flattened neutral pair, $z=1.2$ nm & $0.00016$ in $\delta U$ & $N=256\to512$ at matched axial nodes & Global cutoff and other pair positions\\
Circular $1s$ binding & $0.086$ (A), $<0.002$ (B,C); $0.359$ (A, box) & Fixed-box grid refinement; earlier $L=160\to320$ nm test & Full discretization error\\
Projected potential $W_\eta$ & $<0.001$ & Combined relative-grid refinement & Centre sampling and internal-state coupling\\
Planar bilayer binding & $<0.006$ & Gaussian basis $24\to32$ & Absolute eigenvalue error\\
MoS$_2$ fold bound & $<0.003$ & Joint Ritz, quadrature, cutoff refinement & Dielectric model and material uncertainty\\
\bottomrule
\end{tabular}
\end{table*}

\section{Conclusion}
The regularized planar finite-thickness Green construction extends naturally to generalized cylinders by a two-interface boundary representation. The explicit direct Coulomb term and the shared polarization operator permit consistent evaluation of mutual and self-interactions. The analytical circular reference and independent noncircular finite-element calculations validate the normalization and illustrate numerical convergence. At fixed intrinsic perimeter, ovalization gives orientation-dependent neutral-pair corrections; after internal-state averaging the electrostatic contribution is small compared with the illustrative thin-layer geometric term. Flattening introduces nonlocal cross-wall effects: the planar bilayer kernel is accurate at sufficiently large axial wavenumber, but the low-wavenumber discrepancy affects single-carrier polarization energies. The finite-perimeter correction largely cancels for a fixed neutral pair at a straight-wall centre. For a supported fold, the lower-wall shift is nonpositive and the upper-wall shift is bounded by the suspended-film limit, far below the reported PL blueshift. The method is thus a means of isolating and testing the geometric electrostatic contribution, not a replacement for a microscopic electronic and optical model.

\section*{Declarations}
\paragraph{Use of AI-assisted tools.} AI-assisted tools were used in the development of numerical scripts, computational checks and the preparation of the manuscript.
\paragraph{Data and code availability.} The accompanying supplementary source and data archive includes numerical scripts, validation scripts, input/output tables and reproduction instructions. The circular interaction and ground-state calculations use previously studied configurations; no comparison against published raw data is claimed. The supplied validation runs and newly rerun calculations are identified in the README.

\end{document}